\documentclass[11pt]{article}

\usepackage[T1]{fontenc}
\usepackage[margin=1in]{geometry}
\usepackage{amsmath,amssymb,amsthm}
\usepackage{tikz}
\usepackage{subcaption}
\usepackage[hidelinks]{hyperref}

\newtheorem{theorem}{Theorem}
\newtheorem{lemma}[theorem]{Lemma}
\theoremstyle{definition}
\newtheorem{definition}[theorem]{Definition}
\newcommand{\R}{\mathbb{R}}
\newcommand{\Q}{\mathbb{Q}}
\newcommand{\sphere}{\mathbb{S}^{2}}
\newcommand{\psp}{\textsc{PSP-3D}}
\newcommand{\spsp}{\textnormal{\textsc{Spherical PSP-3D}}}
\newcommand{\interior}{\operatorname{int}}

\title{Three-Dimensional Polyhedral Separation on the Unit Sphere Is NP-Complete}
\author{Guannan Guo\\\small Beihang University}
\date{}

\begin{document}
\maketitle

\begin{abstract}
Three-dimensional polyhedral separation asks whether at most $k$ closed
halfspaces can contain one class of points while keeping every point of
the other class out of the interior of their intersection. We prove that
the problem remains NP-complete when all input points have rational
coordinates and lie on the unit sphere. The reduction encodes vertex
cover by tangencies in a disk packing. Pairs of guard points rule out
unintended covers by disks and halfplanes, and inverse stereographic
projection transfers the construction to the sphere.
\end{abstract}

\section{Introduction}

Guo~\cite{guo2026} proved that the three-dimensional polyhedral separation
problem (\psp) is NP-complete. We show that hardness persists when all
points lie on a fixed sphere. In particular, every input point is a
vertex of the convex hull of the combined point set: the tangent plane
at that point meets the sphere only there.

The planar stage of our reduction uses a red-blue covering problem:
closed disks and closed halfplanes cover blue points, while their
interiors must avoid all red guards. Blue points on a region boundary
count as covered, and red points on a boundary are allowed. We discuss
related covering and separation problems in Section~\ref{sec:related}.

\begin{definition}\label{def:spherical}
Let $\sphere=\{x\in\R^3:\|x\|^2=1\}$. An instance of \spsp{} consists of
disjoint finite sets $T,B\subseteq\Q^3\cap\sphere$ and a nonnegative
integer $k$, with $\operatorname{conv}(T)$ full-dimensional in $\R^3$.
As in \psp, all points in $B$ have unit weight and the loss budget is zero.
The question is whether there are $r\le k$ closed halfspaces $H_i=\{x\in\R^3:a_i\cdot x\le\beta_i\}$, with $a_i\ne0$,
such that
\begin{equation}
  T\subseteq P:=\bigcap_{i=1}^{r} H_i,
  \qquad B\cap\interior(P)=\varnothing.
\end{equation}
The interior is taken in $\R^3$, and $P=\R^3$ when $r=0$.
Each coordinate is encoded as a binary numerator and denominator, and
$k$ is encoded as a binary integer.
\end{definition}

\begin{theorem}\label{thm:main}
\spsp{} is NP-complete.
\end{theorem}

\section{Related Work}\label{sec:related}

The \emph{Class Cover} problem arose in classification: given red and
blue points, cover the blue class with a minimum number of red-empty
balls, with each ball centered at a blue point. Cannon and Cowen
established hardness in general metric spaces and gave approximation
algorithms, including a PTAS in fixed-dimensional Euclidean
spaces~\cite{cannoncowen2004}. Bereg et al.~\cite{bereg2012} study
unconstrained planar variants using boxes; among their results, the
problem is polynomial for axis-parallel strips and NP-hard for boxes
and squares. They also report NP-hardness for disks whose centers are
unrestricted, attributing it to a 2008 manuscript by Bautista-Santiago
et al. Our planar construction has the same red-blue covering flavor,
but allows both disks and halfplanes and uses the boundary convention
stated above. The hardness proof here is independent of that manuscript:
it encodes vertex cover in a rational disk packing and uses guards to
control all other admissible regions.

The closest convex-separation result in the plane is the minimum
polygonal separation problem of Edelsbrunner and Preparata. A separator
there is a convex polygon containing one point set whose interior avoids
the other, with boundary points permitted; a minimum-side separator can
be found in $O(n\log n)$ time~\cite{edelsbrunnerpreparata1988}. This is
the planar common-intersection model for halfspaces. Their discussion
also asks whether these techniques extend to three dimensions; our
theorem gives a hardness result for the corresponding 3D
common-halfspace-intersection problem, already when all input points lie
on $\sphere$~\cite{guo2026}. Megiddo studied a different model in which a set of lines
separates the two classes and proved NP-completeness when the number of
lines is part of the input; for fixed $k$ in fixed dimension, separation
by $k$ hyperplanes is polynomial-time decidable~\cite{megiddo1988}.
These results concern different separator families: a single convex
polygon versus the cells of a line arrangement. Bonnet et al. further study the parameterized
complexity of red-blue line separation, proving W[1]-hardness in the
number of lines and fixed-parameter tractability for the axis-parallel
variant when parameterized by either color-class size~\cite{bonnet2018}.
Low-dimensional maximum coverage by halfspaces is another neighboring
framework: Badanidiyuru et al. seek to maximize the number of points in
the union of $k$ ranges, rather than separate two classes by one common
convex intersection~\cite{badanidiyuru2012}.

At the graph-embedding level, Cerioli et al. prove Vertex Cover
NP-complete on penny graphs, using chains of tangent disks to represent
subdivided edges~\cite{cerioli2011}. Our construction adapts this
geometric idea to a different target: it starts from planar
maximum-degree-three Vertex Cover, produces a triangle-free contact
graph with an explicit rational disk packing using radii $1$ and
$1/2$, and preserves the cover budget through the subdivisions.

Guo proved NP-completeness of \psp{} in three dimensions
\cite{guo2026}. We establish hardness under the additional restriction
that every input point is rational and lies on the unit sphere. The
reduction proceeds through the disk-packing contact graph and guarded
planar cuts, then transfers the instance by inverse stereographic
projection; membership in NP follows from the certificate results for
\psp{}.

\section{A rational disk packing for vertex cover}

\begin{definition}[Contact graph]\label{def:contact-graph}
Consider finitely many disks in the plane, each including its boundary.
No two disks overlap in their interiors, but their boundaries may touch.
Such a collection is called a \emph{disk packing}. Its \emph{contact graph}
has one vertex for each disk. Two vertices are joined by an edge exactly
when the corresponding disks touch.
The contact graph is \emph{triangle-free} if no three distinct vertices
are pairwise adjacent. Equivalently, no three disks in the packing are
pairwise tangent.
\end{definition}

As in Cerioli et al.~\cite[proof of Theorem~1.2]{cerioli2011}, we realize
subdivided edges by chains of tangent disks. Our construction changes
the radii locally to keep the coordinates rational.

\begin{lemma}\label{lem:packing}
Vertex Cover is NP-hard on triangle-free contact graphs
(Definition~\ref{def:contact-graph}) given by disk packings with rational
centers and radii in $\{1,1/2\}$.
\end{lemma}

\begin{proof}
We may assume that $V(G)\ne\varnothing$, since adding an isolated
vertex preserves the vertex-cover number.
Start from Vertex Cover on simple planar graphs of maximum degree
three~\cite[Lemma~1]{garey1977}. For each connected component of $G$
with $s\ge3$ vertices, apply the orthogonal drawing algorithm of
Biedl and Kant~\cite[Theorems~3.5 and~4.3 and Section~5]{biedlkant1995}.
It gives a crossing-free drawing on an integer grid with $O(s)$ rows
and columns in polynomial time. Draw a one-vertex component as a grid
point and a two-vertex component as a unit segment. Translate the
component drawings side by side with a blank column between consecutive
drawings. For $n=|V(G)|$, the resulting grid has $O(n)$ rows and columns
because the component sizes sum to $n$. The edges of $G$ correspond
one-to-one to the simple grid paths drawn to represent them: the path
for an edge $uv$ joins the grid points for $u$ and $v$ using only
horizontal and vertical segments. A path may turn at right angles; its
bends are not vertices of $G$. Two such paths meet only at common
endpoints. Split each grid path at every interior grid point, including
each right-angle bend (Figure~\ref{fig:grid-splitting}). The bend then
becomes a shared endpoint of two perpendicular unit-length segments.
We call the resulting unit-length segments \emph{elementary segments}. There are
$O(n^2)$ such segments in total because no unit grid segment is used twice.

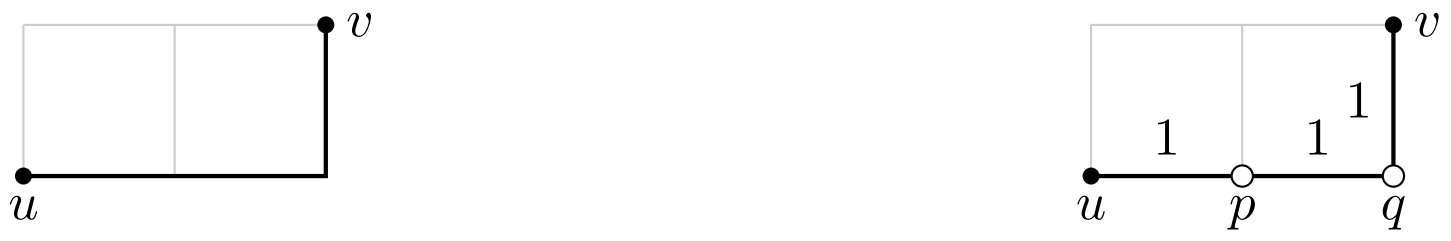
\begin{figure}[htbp]
  \centering
  \begin{subfigure}[t]{0.39\linewidth}
    \centering
    \begin{tikzpicture}[x=1cm,y=1cm,font=\small]
      \path[use as bounding box] (-0.35,-0.55) rectangle (2.45,1.15);
      \draw[black!20,thin] (0,0) grid (2,1);
      \draw[thick] (0,0) -- (2,0) -- (2,1);
      \fill (0,0) circle[radius=1.6pt] (2,1) circle[radius=1.6pt];
      \node[below] at (0,0) {$u$};
      \node[right] at (2,1) {$v$};
    \end{tikzpicture}
    \caption{Grid path for the edge $uv$.}
  \end{subfigure}\hspace{0.03\linewidth}
  \begin{subfigure}[t]{0.39\linewidth}
    \centering
    \begin{tikzpicture}[x=1cm,y=1cm,font=\small]
      \path[use as bounding box] (-0.35,-0.55) rectangle (2.45,1.15);
      \draw[black!20,thin] (0,0) grid (2,1);
      \draw[thick] (0,0) -- node[above] {$1$} (1,0)
                   -- node[above] {$1$} (2,0)
                   -- node[left] {$1$} (2,1);
      \fill (0,0) circle[radius=1.6pt] (2,1) circle[radius=1.6pt];
      \draw[fill=white] (1,0) circle[radius=2pt] (2,0) circle[radius=2pt];
      \node[below] at (0,0) {$u$};
      \node[below] at (1,0) {$p$};
      \node[below] at (2,0) {$q$};
      \node[right] at (2,1) {$v$};
    \end{tikzpicture}
    \caption{Three elementary segments.}
  \end{subfigure}
  \caption{Splitting a grid path before scaling. The open circles mark
    the two interior grid points $p$ and $q$ where the path is split.
    The bend at $q$ is the shared endpoint of the horizontal segment
    $pq$ and the vertical segment $qv$.}
  \label{fig:grid-splitting}
\end{figure}

Scale the drawing by a factor of $20$, so that each elementary segment
now has length $20$. On each scaled segment, center radius-$1$ disks
at intervals of two units, starting at one endpoint and ending at the
other. Use a single disk centered at each shared segment endpoint,
and center a radius-$1$ disk at each isolated vertex of $G$.

Among disks centered on the same segment, only consecutive disks touch.
After scaling, any two disjoint elementary segments are at least $20$
units apart. Each isolated vertex of $G$ is at least $20$ units away from
every elementary segment. On two distinct segments sharing an endpoint,
centers other than the shared center
have distance at least $2\sqrt{2}$ across the segments. Since $2\sqrt{2}>2$,
two disks centered on different segments cannot touch if neither is
centered at the shared endpoint. Thus the
contact graph is a subdivision of $G$. Each original edge is represented
by an even-length path, since each elementary segment contributes ten
contacts. To change the parity, choose one elementary segment on each
edge. On that segment, replace the radius-$1$ disk whose center is $10$
units from one endpoint with two radius-$1/2$ disks whose centers are
$19/2$ and $21/2$ units from the same endpoint. Between the unchanged
disks whose centers are $8$ and $12$ units from that endpoint, the two
new disks create three contacts in place of two (Figure~\ref{fig:parity}).
The replacement is confined to the middle of the segment and creates
no contacts with disks on other segments. For each edge $e$ of $G$, let
$m_e\ge 1$ be the number of elementary segments in its grid path and set
$\ell_e=5m_e$. The replacement adds one contact to the original $10m_e$,
so in the new contact graph $G'$ the edge $e$ becomes a path with
$10m_e+1=2\ell_e+1\ge 11$ edges and $2\ell_e$ internal vertices.
Every internal vertex has degree two. Thus a cycle that uses any edge
of a replacement path must follow that path all the way to both
endpoints. Every cycle therefore has at least $11$ edges, so $G'$ is
triangle-free.

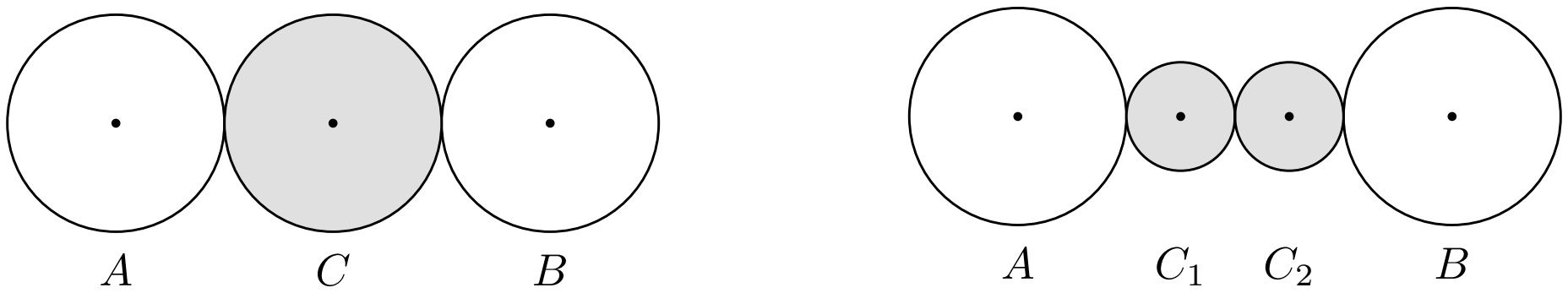
\begin{figure}[htbp]
  \centering
  \begin{subfigure}[t]{0.39\linewidth}
    \centering
    \begin{tikzpicture}[x=0.85cm,y=0.85cm,line width=0.55pt,font=\small]
      \draw (0,0) circle[radius=1] (4,0) circle[radius=1];
      \draw[fill=black!12] (2,0) circle[radius=1];
      \foreach \centerx/\centerlabel in {0/A,2/C,4/B} {
        \fill (\centerx,0) circle[radius=1pt];
        \node[below] at (\centerx,-1.05) {$\centerlabel$};
      }
    \end{tikzpicture}
    \caption{Before: two contacts.}
    \label{fig:parity-before}
  \end{subfigure}\hspace{0.03\linewidth}
  \begin{subfigure}[t]{0.39\linewidth}
    \centering
    \begin{tikzpicture}[x=0.85cm,y=0.85cm,line width=0.55pt,font=\small]
      \draw (0,0) circle[radius=1] (4,0) circle[radius=1];
      \draw[fill=black!12] (1.5,0) circle[radius=0.5]
                          (2.5,0) circle[radius=0.5];
      \foreach \centerx/\centerlabel in {0/A,1.5/C_1,2.5/C_2,4/B} {
        \fill (\centerx,0) circle[radius=1pt];
        \node[below] at (\centerx,-1.05) {$\centerlabel$};
      }
    \end{tikzpicture}
    \caption{After: three contacts.}
    \label{fig:parity-after}
  \end{subfigure}
  \caption{Local disk replacement, drawn to scale. The disks centered at
    $A$ and $B$ stay fixed. The shaded disk centered at $C$ (radius $1$)
    is replaced by two shaded disks centered at $C_1$ and $C_2$ (radius
    $1/2$ each).}
  \label{fig:parity}
\end{figure}

A cover of $G$ extends to a cover of $G'$ by adding $\ell_e$ alternating
internal vertices on the path for each $e$, since at least one endpoint
is already selected. In the reverse direction, a matching of $\ell_e$
edges between internal vertices forces any cover of $G'$ to use at least
$\ell_e$ internal vertices on that path. If neither endpoint is selected,
a matching of $\ell_e+1$ edges on the entire path forces at least
$\ell_e+1$ internal selections. Keep the selected original vertices
and add one endpoint for each edge with neither endpoint selected.
This gives a cover of $G$ of size at most the size of the cover of $G'$
minus $\sum_e\ell_e$. Consequently the new budget is the old budget plus
$\sum_e\ell_e$. The construction uses polynomially many disks, and their
centers are half-integer points on a grid of polynomial size.
\end{proof}

\section{Guarding the tangency points}

In this section, we reduce Vertex Cover on the contact graph to the
following planar decision problem. Given red and blue points in the
plane and a budget $k$, can we choose at most $k$ regions so that every
blue point lies in at least one chosen region and no red point lies in
the interior of any chosen region? Each chosen region must be either a
closed disk of positive radius or a closed halfplane. Blue points on
the boundary count as covered, and red points on the boundary are
allowed. In Section~\ref{sec:sphere}, we use inverse stereographic
projection to turn the constructed planar instance into an equivalent
instance of \spsp{} with the same budget $k$.

We mark the tangency points of the packing disks blue, so that each blue
point represents an edge of the contact graph. We place red guards
outside the packing disks to prevent any disk or halfplane whose interior
avoids the guards from covering two blue points that share no packing
disk. Since the contact graph is triangle-free, this pairwise restriction
ensures that all blue points covered by an admissible region lie in a
single packing disk. Thus covering all blue points with at most $k$
admissible regions is equivalent to choosing at most $k$ vertices that
cover all edges of the contact graph.

\begin{figure}[htbp]
  \centering
  \begin{tikzpicture}[x=1.45cm,y=1.45cm,line width=0.55pt,font=\small]
    \coordinate (CenterU) at (0,0);
    \coordinate (Contact) at (1,0);
    \coordinate (CenterV) at (1.5,0);
    \draw (CenterU) circle[radius=1];
    \draw (CenterV) circle[radius=0.5];
    \draw (CenterU) -- node[midway,above] {$r_u$} (Contact)
                    -- node[midway,above] {$r_v$} (CenterV);
    \fill (CenterU) circle[radius=1.3pt] node[below] {$c_u$};
    \fill (CenterV) circle[radius=1.3pt] node[below] {$c_v$};
    \draw[blue!75!black,thin] (Contact) -- (1,0.68)
      node[above] {$p_{uv}$};
    \fill[blue!75!black] (Contact) circle[radius=2pt];
  \end{tikzpicture}
  \caption{The blue point $p_{uv}$ is where the disks $D_u$ and $D_v$
    touch. The segments from their centers $c_u$ and $c_v$ to $p_{uv}$
    have lengths $r_u$ and $r_v$, respectively.}
  \label{fig:blue-tangency}
\end{figure}
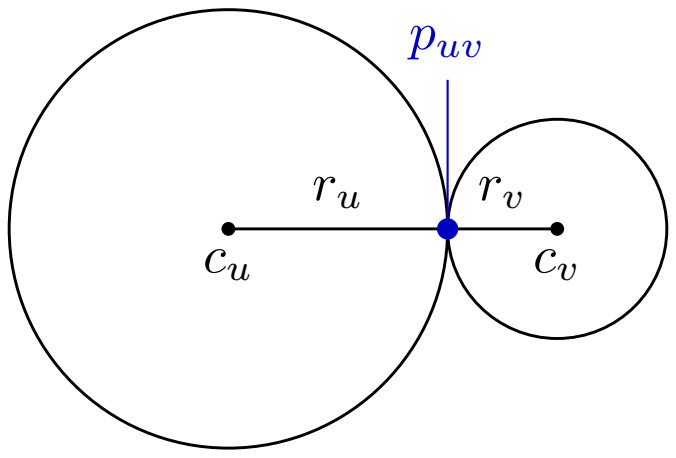

For each vertex $v$ of the contact graph (Definition~\ref{def:contact-graph}),
write $D_v$ for its disk, with center $c_v$ and radius $r_v$. For each
contact $uv$, let
\begin{equation}
  p_{uv}=\frac{r_v c_u+r_u c_v}{r_u+r_v}.
\end{equation}
We call these points blue (Figure~\ref{fig:blue-tangency}). Each blue
point belongs to exactly the two disks defining it: any two packing
disks sharing a point have their centers on opposite rays from it, so
no third packing disk contains that point. Distinct contacts therefore
give distinct blue points.

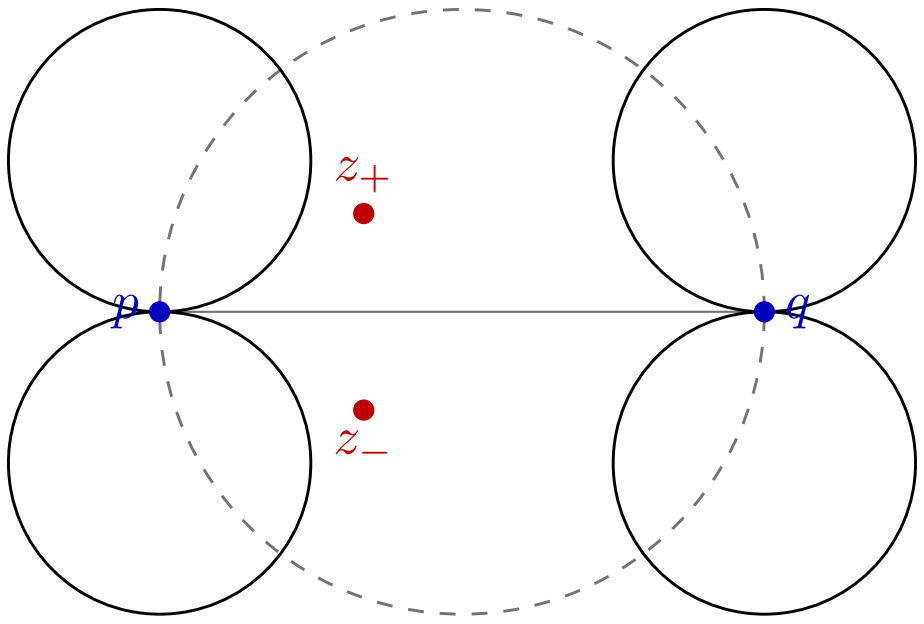
\begin{figure}[!htbp]
  \centering
  \begin{tikzpicture}[x=1cm,y=1cm,line width=0.55pt,font=\small]
    \coordinate (BlueLeft) at (-2,0);
    \coordinate (BlueRight) at (2,0);
    \draw[black!55,dashed] (0,0) circle[radius=2];
    \draw[black!55,thin] (BlueLeft) -- (BlueRight);
    \foreach \centerx in {-2,2} {
      \draw (\centerx,1) circle[radius=1] (\centerx,-1) circle[radius=1];
    }
    \fill[blue!75!black] (BlueLeft) circle[radius=2pt] node[left] {$p$};
    \fill[blue!75!black] (BlueRight) circle[radius=2pt] node[right] {$q$};
    \fill[red!75!black] (-0.65,0.65) circle[radius=2pt] node[above] {$z_+$};
    \fill[red!75!black] (-0.65,-0.65) circle[radius=2pt] node[below] {$z_-$};
  \end{tikzpicture}
  \caption{Guard positions for blue tangency points $p$ and $q$. The
    red guards $z_+$ and $z_-$ lie inside the disk with diameter $pq$
    (dashed boundary), one on each side of the line through $p$ and $q$.
    Both guards lie outside all packing disks (solid boundaries).}
  \label{fig:red-guards}
\end{figure}

For each pair of blue points that do not lie in a common packing disk,
we place two red guards to prevent an admissible region from covering
both. The next lemma finds positions for these guards outside every
packing disk, so all packing disks remain admissible
(Figure~\ref{fig:red-guards}). Lemma~\ref{lem:cover} then shows that any
closed disk or closed halfplane covering both blue points contains at
least one of the guards in its interior.

\begin{lemma}\label{lem:guards}
Let $\mathcal{D}$ be any finite disk packing with rational centers and
positive rational radii. Let $p,q$ be distinct tangency points of
$\mathcal{D}$ that do not lie in a common disk.
One can compute two rational points outside all packing disks. Both
points lie strictly inside the disk with diameter $\overline{pq}$, on
opposite sides of that diameter. The computation takes polynomial time
and the coordinates have polynomial bit length.
\end{lemma}

\begin{proof}
Put $d=q-p$ and $m=(p+q)/2$. For a disk through $p$ with center $c$
and radius $r$, the difference of squared distance and squared radius
along $p+td$ is
\begin{equation}
  \|p+td-c\|^2-r^2=t\bigl(2(p-c)\cdot d+t\|d\|^2\bigr).
\end{equation}
The two disks through $p$ have centers on opposite rays from $p$.
If the line $pq$ is tangent to both, then $x=p+td$ is outside both
for every $t>0$ and outside all other disks for sufficiently small
$t>0$. Take such a rational $t<1$, and let $v$ be a nonzero rational
vector perpendicular to $d$.

If the line through $p$ and $q$ is not tangent to either disk at $p$,
the segment from $p$ to $q$ enters exactly one of them, say the disk
with center $c$ (Figure~\ref{fig:segment-exit}). Since $q$ is outside
that disk, the segment exits it at $x=p+t_*d$, where
\begin{equation}
  t_*=-\frac{2(p-c)\cdot d}{\|d\|^2}\in(0,1).
\end{equation}

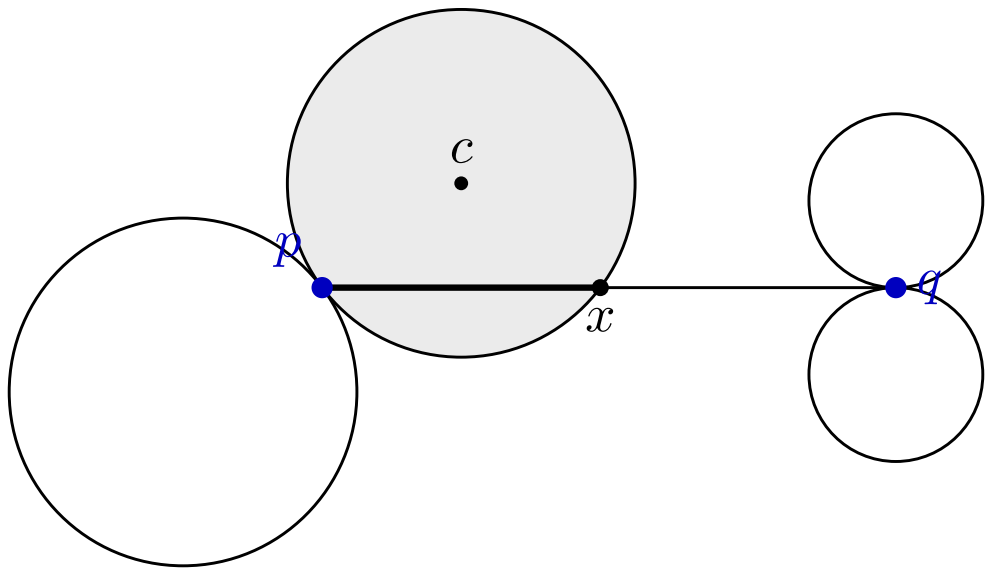
\begin{figure}[!htbp]
  \centering
  \begin{tikzpicture}[x=1.15cm,y=1.15cm,line width=0.55pt,font=\small]
    \coordinate (Entry) at (0,0);
    \coordinate (Exit) at (1.6,0);
    \coordinate (End) at (3.3,0);
    \coordinate (Center) at (0.8,0.6);
    \draw[fill=black!8] (Center) circle[radius=1];
    \draw (-0.8,-0.6) circle[radius=1];
    \draw (3.3,0.5) circle[radius=0.5] (3.3,-0.5) circle[radius=0.5];
    \draw (Entry) -- (End);
    \draw[very thick] (Entry) -- (Exit);
    \fill[blue!75!black] (Entry) circle[radius=2pt] node[above left] {$p$};
    \fill[blue!75!black] (End) circle[radius=2pt] node[right] {$q$};
    \fill (Exit) circle[radius=1.6pt] node[below] {$x$};
    \fill (Center) circle[radius=1.3pt] node[above] {$c$};
  \end{tikzpicture}
  \caption{The segment from $p$ to $q$ enters the shaded disk at $p$ and
    exits it at $x$. The thick segment marks the portion in that disk,
    whose center is $c$. Both $p$ and $q$ are blue tangency points.}
  \label{fig:segment-exit}
\end{figure}

The point $x$ is not interior to any packing disk, and the disks whose
boundaries contain $x$ all share the same tangent line at $x$. Let $v$
be the vector obtained by rotating $x-c$ by $90$ degrees. It is not
parallel to $d$, since $(x-c)\cdot d=-(p-c)\cdot d>0$. Moving along $v$
in either direction from $x$ strictly leaves all the disks through $x$.

In both cases, $x$ lies strictly between $p$ and $q$, so it is in the
interior of the \emph{diameter disk}: the disk centered at the midpoint
$m$ of $\overline{pq}$ with radius $\|q-p\|/2$. For sufficiently small
$s>0$, the points $x+sv$ and $x-sv$ remain strictly inside this disk,
lie on opposite sides of $\overline{pq}$, and are outside all packing
disks (Figure~\ref{fig:diameter-disk}).

\begin{figure}[!htbp]
  \centering
  \begin{subfigure}[t]{0.45\linewidth}
    \centering
    \begin{tikzpicture}[x=0.85cm,y=0.85cm,line width=0.55pt,font=\small]
      \path[use as bounding box] (-1.12,-2.35) rectangle (4.98,2.35);
      \coordinate (BlueLeft) at (0,0);
      \coordinate (BlueRight) at (4.6,0);
      \coordinate (Midpoint) at (2.3,0);
      \coordinate (BasePoint) at (1.2,0);
      \coordinate (DiskCenter) at (0,1);
      \coordinate (GuardUpper) at (1.2,0.55);
      \coordinate (GuardLower) at (1.2,-0.55);
      \draw[fill=black!4,draw=black!55,dashed] (Midpoint) circle[radius=2.3];
      \draw[fill=black!12,fill opacity=0.5] (DiskCenter) circle[radius=1];
      \draw (0,-1) circle[radius=1];
      \draw[black!55] (BlueLeft) -- (BlueRight);
      \draw[black!55,thin] (GuardLower) -- (GuardUpper);
      \fill (DiskCenter) circle[radius=1.3pt] node[above] {$c$};
      \fill (Midpoint) circle[radius=1.3pt] node[below] {$m$};
      \fill (BasePoint) circle[radius=1.3pt] node[below right,inner sep=2pt] {$x$};
      \fill[blue!75!black] (BlueLeft) circle[radius=2pt] node[left] {$p$};
      \fill[blue!75!black] (BlueRight) circle[radius=2pt] node[right] {$q$};
      \fill[red!75!black] (GuardUpper) circle[radius=2pt] node[above right] {$x+sv$};
      \fill[red!75!black] (GuardLower) circle[radius=2pt] node[below right] {$x-sv$};
    \end{tikzpicture}
    \caption{The line through $p$ and $q$ is tangent at $p$.}
  \end{subfigure}\hspace{0.025\linewidth}
  \begin{subfigure}[t]{0.45\linewidth}
    \centering
    \begin{tikzpicture}[x=0.85cm,y=0.85cm,line width=0.55pt,font=\small]
      \path[use as bounding box] (-1.12,-2.35) rectangle (4.98,2.35);
      \coordinate (BlueLeft) at (0,0);
      \coordinate (BlueRight) at (4.6,0);
      \coordinate (Midpoint) at (2.3,0);
      \coordinate (BasePoint) at (1.2,0);
      \coordinate (DiskCenter) at (0.6,0.8);
      \coordinate (PossibleCenter) at (1.5,-0.4);
      \coordinate (GuardUpper) at (1.84,0.48);
      \coordinate (GuardLower) at (0.56,-0.48);
      \draw[fill=black!4,draw=black!55,dashed] (Midpoint) circle[radius=2.3];
      \draw[fill=black!12,fill opacity=0.5] (DiskCenter) circle[radius=1];
      \draw[densely dotted,line cap=round,line width=0.75pt]
        (PossibleCenter) circle[radius=0.5];
      \draw[black!55] (BlueLeft) -- (BlueRight);
      \draw[black!55,thin] (GuardLower) -- (GuardUpper);
      \fill (DiskCenter) circle[radius=1.3pt] node[above] {$c$};
      \fill (Midpoint) circle[radius=1.3pt] node[below] {$m$};
      \fill (BasePoint) circle[radius=1.3pt] node[above left,inner sep=2pt] {$x$};
      \fill[blue!75!black] (BlueLeft) circle[radius=2pt] node[left] {$p$};
      \fill[blue!75!black] (BlueRight) circle[radius=2pt] node[right] {$q$};
      \fill[red!75!black] (GuardUpper) circle[radius=2pt] node[above right] {$x+sv$};
      \fill[red!75!black] (GuardLower) circle[radius=2pt] node[below left] {$x-sv$};
    \end{tikzpicture}
    \caption{The segment enters the disk centered at $c$.}
  \end{subfigure}
  \caption{Guard placement in the two cases. Solid circles bound packing
    disks, and dashed circles bound the diameter disk of $\overline{pq}$.
    In (a), the line through $p$ and $q$ is tangent to both packing disks
    at $p$, and the guards are placed along a perpendicular through $x$.
    In (b), the dotted circle shows a possible second packing disk tangent
    to the disk centered at $c$ at the exit point $x$. The guards lie along
    the tangent line at $x$. In both cases, the guards lie strictly inside
    the diameter disk, on opposite sides of $\overline{pq}$.}
  \label{fig:diameter-disk}
\end{figure}
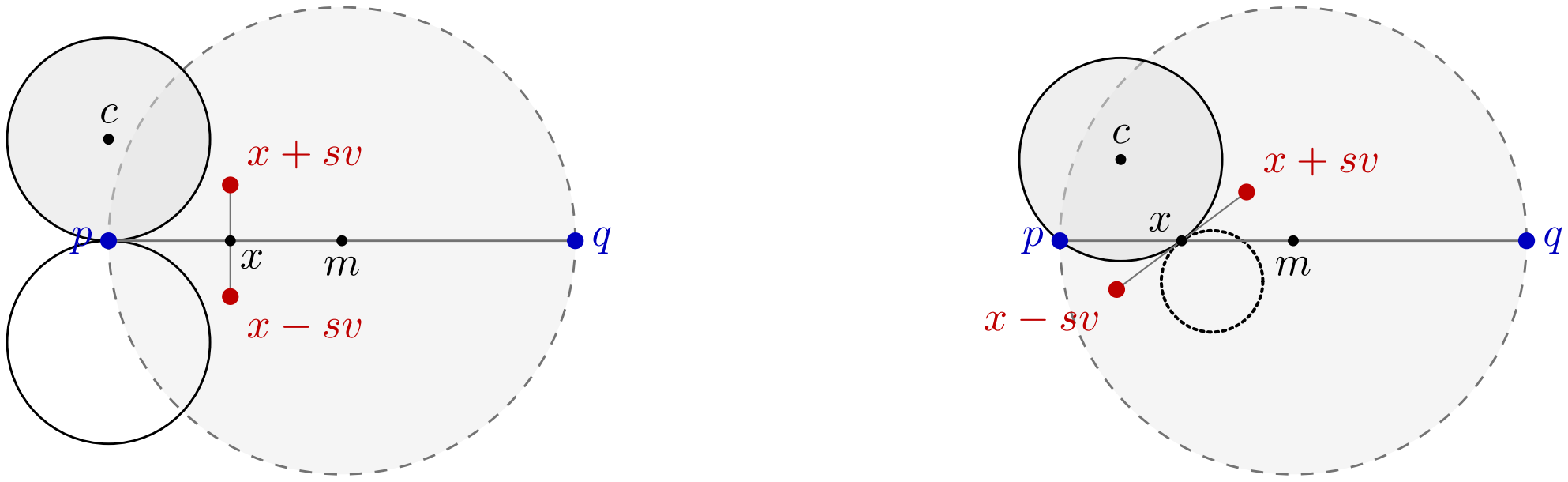

We choose the step $s$ separately for each pair $p,q$ of tangency points
that do not lie in a common packing disk. Each guard must be farther
than $r$ from the center $c$ of every packing disk of radius $r$, and
closer than $\|d\|/2$ to the midpoint $m$. Squaring these distances gives
the following tests, for both signs and every packing disk:
\begin{equation}
  \|x\pm sv-c\|^2-r^2>0,\qquad \|d\|^2/4-\|x\pm sv-m\|^2>0.
\end{equation}
The guard coordinates depend linearly on $s$, so expanding the squared
distances gives only constant, $s$, and $s^2$ terms, with rational
coefficients.

For each resulting inequality $f(s)>0$, let $j\ge 0$ be the smallest
exponent of $s$ with a nonzero coefficient in $f(s)$. Write
\begin{equation}
  f(s)=s^j\left(a+\sum_{i=j+1}^{2} a_i s^{i-j}\right),
\end{equation}
where $a$ is the nonzero coefficient of $s^j$. In both cases, the guards
satisfy all placement conditions for every sufficiently small positive
$s$. As $s$ tends to zero from above, each term in the sum tends to zero.
If $a$ were negative, the expression in parentheses would therefore be
negative for sufficiently small positive $s$. For such $s$, the factor
$s^j$ is positive, so multiplying by it gives $f(s)<0$. This contradicts
the placement condition $f(s)>0$, so $a>0$.

Since all the inequalities hold for sufficiently small positive $s$, we
may restrict our search to positive steps of at most $1/2$. For each
inequality $f(s)>0$, define
\begin{equation}
  B_f=\sum_{i=j+1}^{2}|a_i|.
\end{equation}
Since $s^{i-j}\le s$ for $i>j$, the sum in parentheses satisfies
\begin{equation}
  \left|\sum_{i=j+1}^{2} a_i s^{i-j}\right| \le s B_f.
\end{equation}
To keep the expression in parentheses positive, it suffices to bound
the absolute value of the sum by half of $a$. We therefore use the
upper bound
\begin{equation}
  s_f=\frac{a}{2(1+B_f)}.
\end{equation}
If the step size is at most $s_f$, then
\begin{align}
  s B_f
  &\le s_f B_f
   = \frac{a B_f}{2(1+B_f)}
   = \frac{a}{2}\cdot \frac{B_f}{1+B_f}
   \le \frac{a}{2},\\
  f(s)
  &= s^j\left(a+\sum_{i=j+1}^{2} a_i s^{i-j}\right)
   \ge s^j\left(a-\left|\sum_{i=j+1}^{2} a_i s^{i-j}\right|\right)
   \ge s^j(a-s B_f)
   \ge \frac{s^j a}{2} > 0.
\end{align}
The $1$ in the denominator keeps the bound defined when the coefficient
sum is zero. To satisfy all the inequalities with the same step size,
we take the minimum over their bounds and $1/2$:
\begin{equation}
  s = \min\left\{\frac{1}{2},\ \min_f s_f\right\}.
\end{equation}
The same rule applies to the initial step $t$ in the tangent case.
Each bound uses a fixed number of rational operations; taking minima
uses only exact comparisons. The construction thus has polynomial
running time and polynomial output bit length.
\end{proof}

\begin{lemma}\label{lem:cover}
Let $\mathcal{D}$ be a finite disk packing with rational centers and
positive rational radii. Assume that its contact graph is triangle-free
and that its tangency points are marked blue.
One can construct in polynomial time a finite set $R$ of rational red
points outside all packing disks such that the following holds: if $C$
is either a closed disk of positive radius or a closed halfplane and
$\operatorname{int}(C)\cap R=\varnothing$, then all blue points covered
by $C$ are contained in a single packing disk, provided that $C$ covers
at least one blue point.
\end{lemma}

\begin{proof}
For every pair $p,q$ with no common packing disk, add the two points
of Lemma~\ref{lem:guards} to $R$. Let $D$ be a candidate region, either
a closed disk or a closed halfplane, and write
\begin{equation}
  D=\{z:F_D(z)\ge0\},\qquad
  F_D(z)=\lambda\|z\|^2+u\cdot z+\gamma,\qquad \lambda\le0.
\end{equation}
Here $\lambda=0$ and $u\ne0$ when $D$ is a halfplane, while
$\lambda<0$ when $D$ is a disk. Assume $F_D(p)\ge0$ and
$F_D(q)\ge0$; that is, $D$ covers both $p$ and $q$. Write either guard as
$z=(1-\theta)p+\theta q+w$, where $w\perp(q-p)$ and $0<\theta<1$.
The bounds on $\theta$ follow because $z$ lies in the open disk with
diameter $\overline{pq}$ (Figure~\ref{fig:guard-decomposition}).

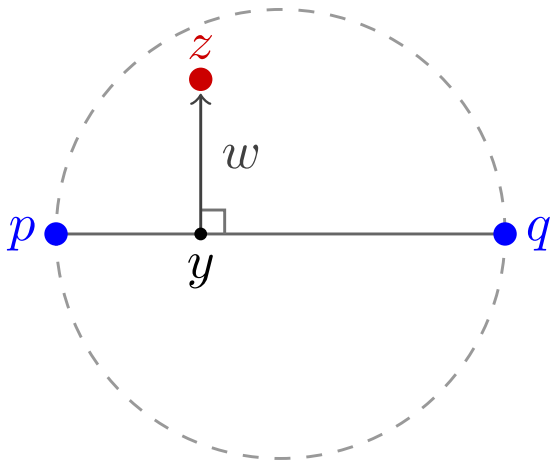
\begin{figure}[!htbp]
  \centering
  \begin{tikzpicture}[x=0.66cm,y=0.66cm,line width=0.55pt,font=\small]
    \coordinate (blueleft) at (-2.25,0);
    \coordinate (blueright) at (2.25,0);
    \coordinate (foot) at (-0.8,0);
    \coordinate (guard) at (-0.8,1.55);
    \draw[black!40,dashed] (0,0) circle[radius=2.25];
    \draw[black!60] (blueleft) -- (blueright);
    \draw[black!55] (foot) ++(0.24,0) -- ++(0,0.24) -- ++(-0.24,0);
    \draw[->,black!75,shorten >=2.7pt] (foot) -- (guard)
      node[midway,right] {$w$};
    \fill (foot) circle[radius=1.2pt] node[below] {$y$};
    \fill[blue] (blueleft) circle[radius=2.2pt] node[left] {$p$};
    \fill[blue] (blueright) circle[radius=2.2pt] node[right] {$q$};
    \fill[red!80!black] (guard) circle[radius=2.2pt] node[above] {$z$};
  \end{tikzpicture}
  \caption{The guard $z$ projects orthogonally to
    $y=(1-\theta)p+\theta q$, with $w=z-y$. The interior of the disk
    bounded by the dashed circle projects onto the open segment from
    $p$ to $q$, so $0<\theta<1$.}
  \label{fig:guard-decomposition}
\end{figure}

Set $m=(p+q)/2$ and $y=(1-\theta)p+\theta q$. Since
$z-m=(\theta-\frac12)(q-p)+w$ and $w\perp(q-p)$, the first identity
follows. Expanding $\|y\|^2$ gives the second:
\begin{align}
  \|z-m\|^2
    &=\left(\theta-\frac12\right)^2\|q-p\|^2+\|w\|^2,\\
  \|(1-\theta)p+\theta q\|^2
    &=(1-\theta)\|p\|^2+\theta\|q\|^2
      -\theta(1-\theta)\|q-p\|^2.
\end{align}
Substituting these identities into $F_D(z)$, and using
$y-m\perp w$, yields
\begin{equation}
  F_D(z)=(1-\theta)F_D(p)+\theta F_D(q)
     +(-\lambda)\bigl(\|p-m\|^2-\|z-m\|^2\bigr)
     +(u+2\lambda m)\cdot w.
\end{equation}
The perpendicular components $w$ of the two guards point in opposite
directions. For $\lambda<0$, choose a guard with nonnegative last term;
the diameter-disk term is strictly positive. For $\lambda=0$, the last
term is strictly positive for one guard unless $u$ is parallel to
$q-p$. In that case $F_D(p)\ne F_D(q)$, so their convex combination is
strictly positive. Hence in every case at least one guard has $F_D(z)>0$,
contradicting interior avoidance.

Figure~\ref{fig:two-guards-cover} illustrates the disk and halfplane cases.

\begin{figure}[!htbp]
  \centering
  \begin{subfigure}[t]{0.485\linewidth}
    \centering
    \begin{tikzpicture}[x=0.86cm,y=0.86cm,line width=0.55pt,font=\small]
      \path[use as bounding box] (-0.55,-2.65) rectangle (5.05,2.75);
      \coordinate (p) at (0,0);
      \coordinate (q) at (4.5,0);
      \coordinate (m) at (2.25,0);
      \coordinate (x) at (1.15,0);
      \coordinate (zp) at (1.15,1.8);
      \coordinate (zm) at (1.15,-1.8);
      \draw[fill=black!3,draw=black!60]
        (2.25,0.4) circle[radius=2.285279];
      \draw[black!40,dashed] (m) circle[radius=2.25];
      \draw[black!50] (p) -- (q);
      \draw[black!35,densely dashed] (zm) -- (zp);
      \fill (m) circle[radius=1.2pt] node[below] {$m$};
      \fill (x) circle[radius=1.2pt] node[below left] {$x$};
      \fill[blue] (p) circle[radius=2.2pt] node[left] {$p$};
      \fill[blue] (q) circle[radius=2.2pt] node[right] {$q$};
      \fill[red!80!black] (zp) circle[radius=2.2pt]
        node[above left] {$z_+$};
      \fill[red!80!black] (zm) circle[radius=2.2pt]
        node[below left] {$z_-$};
    \end{tikzpicture}
    \caption{Disk candidate ($\lambda<0$).}
  \end{subfigure}\hfill
  \begin{subfigure}[t]{0.485\linewidth}
    \centering
    \begin{tikzpicture}[x=0.86cm,y=0.86cm,line width=0.55pt,font=\small]
      \path[use as bounding box] (-0.55,-2.65) rectangle (5.05,2.75);
      \coordinate (p) at (0,0);
      \coordinate (q) at (4.5,0);
      \coordinate (m) at (2.25,0);
      \coordinate (x) at (1.15,0);
      \coordinate (zp) at (1.15,1.8);
      \coordinate (zm) at (1.15,-1.8);
      \shade[bottom color=black!7,top color=black!1]
        (-0.55,0.099) -- (5.05,-0.909) -- (5.05,2.75) -- (-0.55,2.75) -- cycle;
      \draw[black!40,dashed] (m) circle[radius=2.25];
      \draw[black!50] (p) -- (q);
      \draw[black!35,densely dashed] (zm) -- (zp);
      \draw[thick] (-0.55,0.099) -- (5.05,-0.909);
      \draw[->,black!65] (2,-0.36) -- (2.13,0.45)
        node[above right] {$u$};
      \fill (m) circle[radius=1.2pt] node[below] {$m$};
      \fill (x) circle[radius=1.2pt] node[below left] {$x$};
      \fill[blue] (p) circle[radius=2.2pt] node[left] {$p$};
      \fill[blue] (q) circle[radius=2.2pt] node[right] {$q$};
      \fill[red!80!black] (zp) circle[radius=2.2pt]
        node[above left] {$z_+$};
      \fill[red!80!black] (zm) circle[radius=2.2pt]
        node[below left] {$z_-$};
    \end{tikzpicture}
    \caption{Halfplane candidate ($\lambda=0$).}
  \end{subfigure}
  \caption{The dashed circle has diameter $\overline{pq}$, and the guards
    $z_+$ and $z_-$ lie inside it on opposite sides of $\overline{pq}$.
    In each panel the closed disk or halfplane contains $p$ and $q$; at
    least one guard therefore lies in its strict interior.}
  \label{fig:two-guards-cover}
\end{figure}
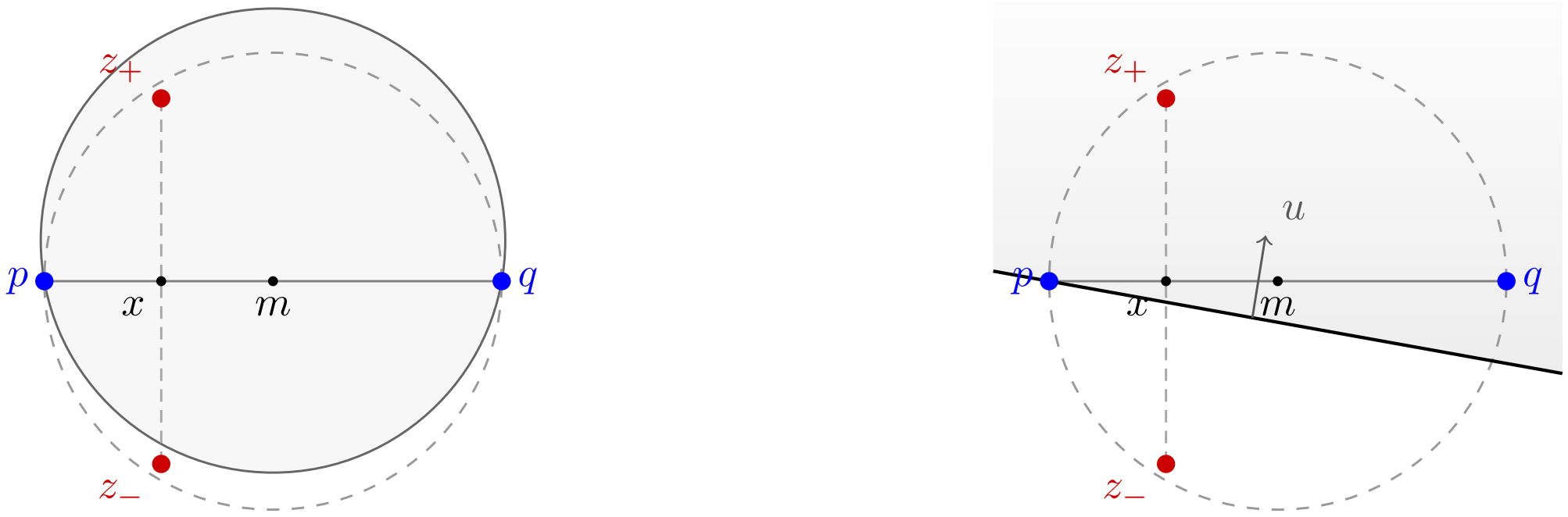

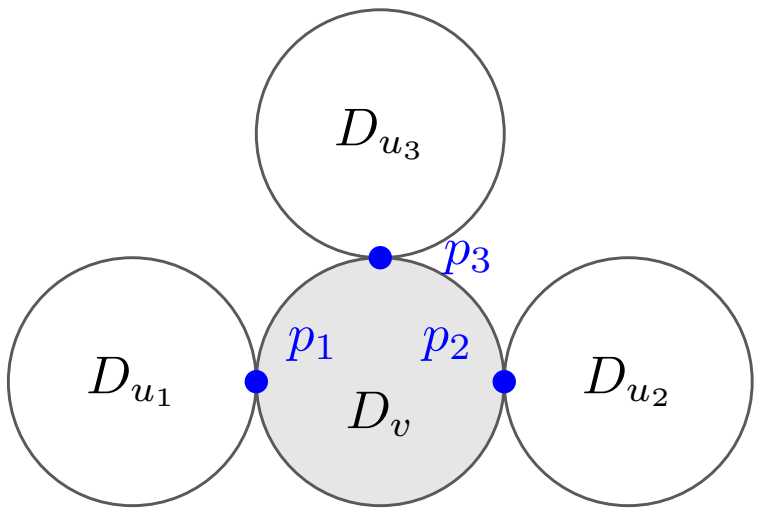
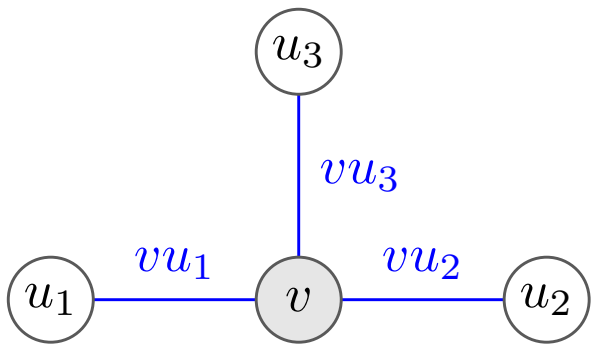
\begin{figure}[!htbp]
  \centering
  \begin{subfigure}[t]{0.485\linewidth}
    \centering
    \begin{tikzpicture}[x=0.82cm,y=0.82cm,line width=0.55pt,font=\small]
      \path[use as bounding box] (-3.12,-1.12) rectangle (3.12,3.12);
      \draw[draw=black!65,fill=black!10] (0,0) circle[radius=1];
      \draw[black!65] (-2,0) circle[radius=1]
        (2,0) circle[radius=1] (0,2) circle[radius=1];
      \node at (0,-0.26) {$D_v$};
      \node at (-2,0) {$D_{u_1}$};
      \node at (2,0) {$D_{u_2}$};
      \node at (0,2) {$D_{u_3}$};
      \fill[blue] (-1,0) circle[radius=2.2pt]
        node[above right,xshift=2pt] {$p_1$};
      \fill[blue] (1,0) circle[radius=2.2pt]
        node[above left,xshift=-2pt] {$p_2$};
      \fill[blue] (0,1) circle[radius=2.2pt]
        node[right,xshift=8pt] {$p_3$};
    \end{tikzpicture}
    \caption{Disk packing.}
  \end{subfigure}\hfill
  \begin{subfigure}[t]{0.485\linewidth}
    \centering
    \begin{tikzpicture}[x=0.82cm,y=0.82cm,line width=0.55pt,font=\small]
      \path[use as bounding box] (-3.12,-1.12) rectangle (3.12,3.12);
      \draw[blue] (-2,0) -- (0,0) node[midway,above] {$vu_1$};
      \draw[blue] (0,0) -- (2,0) node[midway,above] {$vu_2$};
      \draw[blue] (0,0) -- (0,2) node[midway,right] {$vu_3$};
      \node[draw=black!65,fill=black!10,circle,inner sep=0pt,
        minimum size=16pt] at (0,0) {$v$};
      \foreach \vertex/\horizontal/\vertical in {1/-2/0,2/2/0,3/0/2} {
        \node[draw=black!65,fill=white,circle,inner sep=0pt,
          minimum size=16pt] at (\horizontal,\vertical) {$u_{\vertex}$};
      }
    \end{tikzpicture}
    \caption{Contact graph.}
  \end{subfigure}
  \caption{Each blue tangency point $p_i$ between $D_v$ and $D_{u_i}$
    corresponds to the blue edge $vu_i$. The three edges share the
    endpoint $v$, and the corresponding disk $D_v$ contains all three
    blue points on its boundary.}
  \label{fig:common-disk}
\end{figure}

For any two distinct blue points covered by the same admissible region $D$,
the corresponding edges in the contact graph of $\mathcal{D}$ share an
endpoint. Indeed, the guard construction forces the two points to lie in
a common packing disk, and the vertex representing that disk is an endpoint
of both edges. If two such edges are
$vu_1$ and $vu_2$, the only edge incident to both $u_1$ and $u_2$ but not
incident to $v$ is $u_1u_2$, which would form a triangle. Since the contact graph is
triangle-free, every edge corresponding to a covered blue point must
therefore have $v$ as an endpoint in the contact graph. Thus the disk $D_v$ contains all these blue points
(Figure~\ref{fig:common-disk}). If only one blue point is covered, either
of its two tangent disks suffices. The construction adds at most two
guards per pair of blue points.
\end{proof}

\section{Transfer to the unit sphere}\label{sec:sphere}

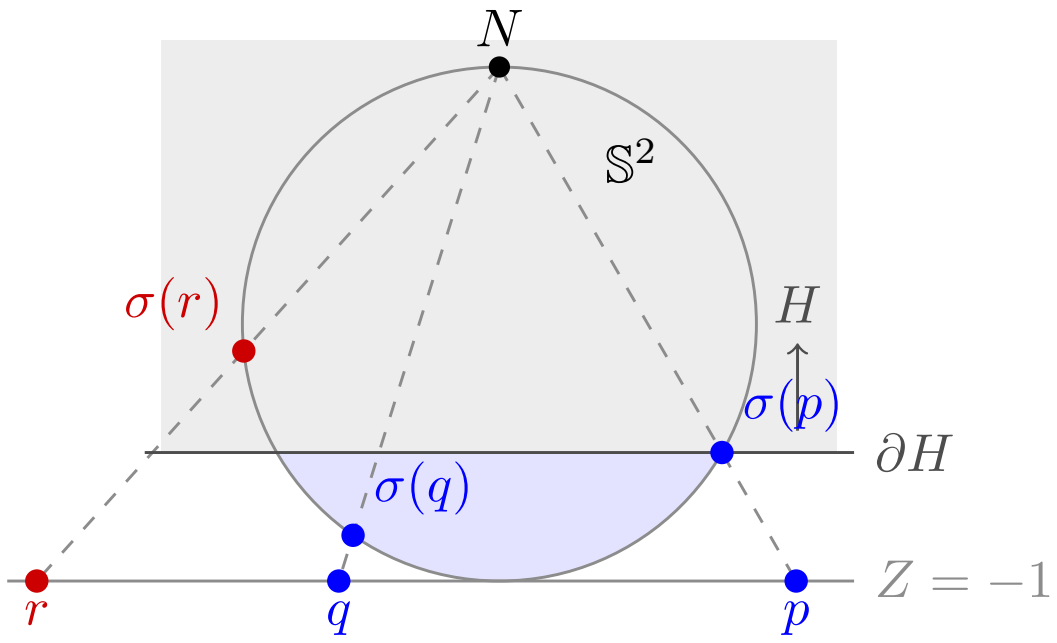
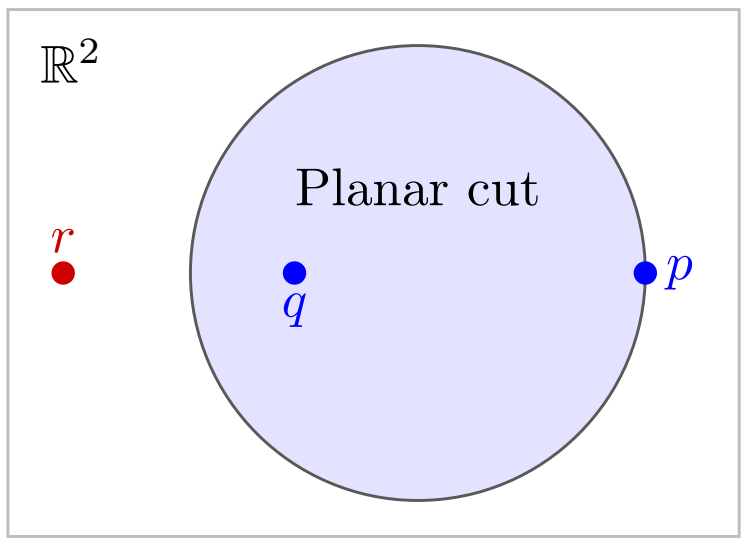
\begin{figure}[!htbp]
  \centering
  \begin{subfigure}[t]{0.55\linewidth}
    \centering
    \begin{tikzpicture}[x=0.85cm,y=0.85cm,line width=0.55pt,font=\small]
      \path[use as bounding box] (-3.9,-2.6) rectangle (3.9,2.55);
      \coordinate (north) at (0,2);
      \coordinate (redplanar) at (-3.6,-2);
      \coordinate (innerplanar) at (-1.25,-2);
      \coordinate (edgeplanar) at (2.3094,-2);
      \coordinate (redimage) at (-1.98895,-0.20994);
      \coordinate (innerimage) at (-1.13879,-1.64413);
      \coordinate (edgeimage) at (1.73205,-1);
      \fill[black!7] (-2.63,-1) rectangle (2.63,2.21);
      \begin{scope}
        \clip (0,0) circle[radius=2];
        \fill[blue!11] (-2.1,-2.05) rectangle (2.1,-1);
      \end{scope}
      \draw[black!45] (0,0) circle[radius=2];
      \draw[black!45,dashed] (north) -- (redplanar)
        (north) -- (innerplanar) (north) -- (edgeplanar);
      \draw[black!70] (-2.76,-1) -- (2.76,-1) node[right] {$\partial H$};
      \draw[black!45] (-3.83,-2) -- (2.76,-2) node[right] {$Z=-1$};
      \draw[->,black!70] (2.32,-0.83) -- (2.32,-0.15) node[above] {$H$};
      \node at (1.03,1.27) {$\sphere$};
      \fill (north) circle[radius=2pt] node[above] {$N$};
      \fill[red!80!black] (redimage) circle[radius=2.2pt]
        node[above left] {$\sigma(r)$};
      \fill[blue] (edgeimage) circle[radius=2.2pt]
        node[above right] {$\sigma(p)$};
      \fill[blue] (innerimage) circle[radius=2.2pt]
        node[above right] {$\sigma(q)$};
      \fill[red!80!black] (redplanar) circle[radius=2.2pt] node[below] {$r$};
      \fill[blue] (edgeplanar) circle[radius=2.2pt] node[below] {$p$};
      \fill[blue] (innerplanar) circle[radius=2.2pt] node[below] {$q$};
    \end{tikzpicture}
    \caption{A cross-section through $N$.}
  \end{subfigure}\hfill
  \begin{subfigure}[t]{0.42\linewidth}
    \centering
    \begin{tikzpicture}[x=0.85cm,y=0.85cm,line width=0.55pt,font=\small]
      \path[use as bounding box] (-3.24,-2.6) rectangle (2.57,2.55);
      \draw[black!26] (-3.19,-2.05) rectangle (2.5,2.05);
      \node[anchor=north west] at (-3.10,1.98) {$\R^2$};
      \draw[fill=blue!11,draw=black!65] (0,0) circle[radius=1.77];
      \node at (0,0.67) {Planar cut};
      \fill[red!80!black] (-2.76,0) circle[radius=2.2pt] node[above] {$r$};
      \fill[blue] (1.77,0) circle[radius=2.2pt] node[right] {$p$};
      \fill[blue] (-0.96,0) circle[radius=2.2pt] node[below] {$q$};
    \end{tikzpicture}
    \caption{The planar cut seen from above.}
  \end{subfigure}
  \caption{The gray side of $\partial H$ contains the north pole $N$
    and the red image $\sigma(r)$. The dashed rays show how $p$, $q$,
    and $r$ map to the sphere. The point $\sigma(p)$ lies on
    $\partial H$, and $\sigma(q)$ lies outside $H$, so $p$ and $q$
    both belong to the shaded planar cut. The red point $r$ is outside
    the cut because $\sigma(r)$ is strictly inside $H$.}
  \label{fig:planar-cut}
\end{figure}

We now turn the planar covering instance into an instance of \spsp{}
with the same budget $k$. We move the red and blue points to the sphere
using inverse stereographic projection $\sigma:\R^2\to\sphere\setminus\{N\}$,
where $N=(0,0,1)$ is the north pole. For a closed halfspace
$H\subseteq\R^3$, the associated planar cut consists of all points
$z\in\R^2$ for which $\sigma(z)$ lies on the boundary of $H$ or outside
$H$. Each halfspace in the separator must contain $N$ and the image
$\sigma(r)$ of every planar red point $r$ (Figure~\ref{fig:planar-cut}).

Under these conditions, the
planar cut is a closed disk of positive radius, a closed halfplane, a
singleton (a set consisting of one point), or the empty set. If the cut
is a disk or a halfplane, its interior contains no red guard. By
Lemma~\ref{lem:cover}, if such a cut covers any blue points, they all
lie in a single packing disk. An empty cut covers no blue points.
If a singleton cut covers a blue point, either of the two packing disks
tangent at that point also covers it.

We add three more red points to ensure that the convex hull of
the spherical red set is full-dimensional. We then prove that the
reduction preserves feasibility in both directions and that \spsp{}
belongs to NP.

The projection $\sigma$ is given by
\begin{equation}
  \sigma(z_1,z_2)=\frac{(2z_1,2z_2,\|z\|^2-1)}{1+\|z\|^2}.
\end{equation}
For the nonempty packing of Lemma~\ref{lem:packing}, construct the blue points
and guards above. Add to $R$ the three points
$(L,0),(0,L),(L,L)$, where
$L=1+\max(\{\|c_v\|_\infty+r_v:v\in V(G')\}\cup\{0\})$.
They are noncollinear and outside all packing disks. Set
\begin{equation}
  T=\{N\}\cup\sigma(R),\qquad
  B=\{\sigma(p_{uv}):uv\in E(G')\},
\end{equation}
and keep the vertex-cover budget for $G'$. All points have rational
coordinates. The sets $T$ and $B$ are disjoint because the planar red
points avoid every packing disk and $\sigma$ is injective.

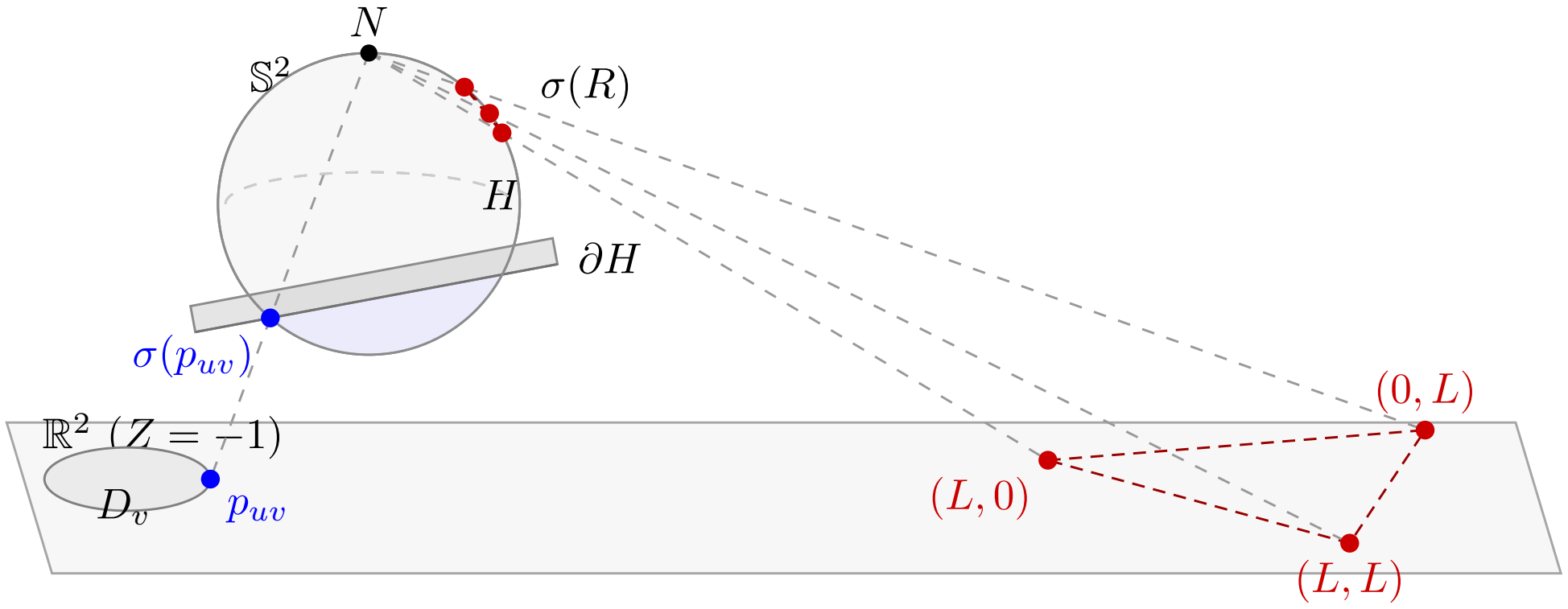
\begin{figure}[!htbp]
  \centering
  \begin{tikzpicture}[x=0.62cm,y=0.62cm,line width=0.55pt,font=\small]
    \path[use as bounding box] (-5.35,-5.25) rectangle (15.8,2.65);
    \coordinate (N) at (0,2);
    \coordinate (pplanar) at (-2.1,-3.65);
    \coordinate (rone) at (9,-3.4);
    \coordinate (rtwo) at (14,-3.0);
    \coordinate (rthree) at (13,-4.5);
    \coordinate (sp) at (-1.306,-1.513);
    \coordinate (sone) at (1.765,0.941);
    \coordinate (stwo) at (1.267,1.548);
    \coordinate (sthree) at (1.6,1.2);

    \path[fill=black!3,draw=black!35]
      (-4.8,-2.9) -- (15.2,-2.9) -- (15.8,-4.9) -- (-4.2,-4.9) -- cycle;
    \node[anchor=west] at (-4.55,-3.08) {$\mathbb{R}^2$ ($Z=-1$)};
    \draw[fill=black!8,draw=black!50]
      (-3.2,-3.65) ellipse [x radius=1.1,y radius=0.42];
    \node at (-3.25,-4.02) {$D_v$};
    \draw[red!60!black,densely dashed]
      (rone) -- (rtwo) -- (rthree) -- cycle;

    \path[fill=black!3,draw=black!45] (0,0) circle[radius=2];
    \path[fill=blue!9,fill opacity=0.75]
      (sp) arc[start angle=229.1,end angle=331.7,radius=2] -- cycle;
    \draw[black!25,dashed]
      (-1.9,0) arc[start angle=180,end angle=0,x radius=1.9,y radius=0.42];

    \draw[black!40,dashed] (N) -- (pplanar);
    \draw[black!40,dashed] (N) -- (rone);
    \draw[black!40,dashed] (N) -- (rtwo);
    \draw[black!40,dashed] (N) -- (rthree);

    \path[fill=black!45,fill opacity=0.22,draw=black!45]
      (-2.3,-1.70) -- (2.5,-0.80) -- (2.436,-0.456) -- (-2.364,-1.356) -- cycle;
    \draw[black!55] (-2.3,-1.70) -- (2.5,-0.80);
    \node[anchor=west] at (2.55,-0.72) {$\partial H$};
    \node at (1.75,0.12) {$H$};

    \draw[black!45] (0,0) circle[radius=2];
    \draw[black!20,dashed]
      (-1.9,0) arc[start angle=180,end angle=0,x radius=1.9,y radius=0.42];
    \draw[red!60!black,densely dashed]
      (sone) -- (stwo) -- (sthree) -- cycle;

    \fill (N) circle[radius=2pt] node[above] {$N$};
    \fill[blue] (pplanar) circle[radius=2.2pt]
      node[below right] {$p_{uv}$};
    \fill[blue] (sp) circle[radius=2.2pt]
      node[below left] {$\sigma(p_{uv})$};
    \fill[red!80!black] (rone) circle[radius=2.2pt]
      node[below left] {$(L,0)$};
    \fill[red!80!black] (rtwo) circle[radius=2.2pt]
      node[above] {$(0,L)$};
    \fill[red!80!black] (rthree) circle[radius=2.2pt]
      node[below] {$(L,L)$};
    \fill[red!80!black] (sone) circle[radius=2.2pt];
    \fill[red!80!black] (stwo) circle[radius=2.2pt];
    \fill[red!80!black] (sthree) circle[radius=2.2pt];
    \node[anchor=west] at (2.05,1.55) {$\sigma(R)$};
    \node[anchor=west] at (-1.8,1.72) {$\sphere$};
  \end{tikzpicture}
  \caption{Schematic inverse stereographic projection. A planar point
    $z=(z_1,z_2)$ is represented on $Z=-1$ by $(2z_1,2z_2,-1)$, and the
    ray from $N$ through that point meets $\sphere$ at $\sigma(z)$. Thus
    $D_v$ maps to a spherical cap and $p_{uv}$ maps to its boundary. The
    tilted patch depicts the boundary of a halfspace containing $N$ and
    all red guards, with $\sigma(p_{uv})$ on the boundary. The three
    noncollinear added guards and $N$ map to four noncoplanar points, so
    $\operatorname{conv}(T)$ is full-dimensional.}
  \label{fig:stereographic-cap}
\end{figure}

Figure~\ref{fig:stereographic-cap} illustrates the spherical and planar
geometry of this construction.

Write a halfspace as $H=\{x:a\cdot x\le\beta\}$ with
$a=(b,\alpha)\in\R^2\times\R$. Since $N\in H$, we have $\alpha\le\beta$.
For a point $z\in\R^2$, the image $\sigma(z)$ lies on the boundary of
$H$ when $a\cdot\sigma(z)=\beta$ and outside $H$ when
$a\cdot\sigma(z)>\beta$. Substituting the formula for $\sigma(z)$ into
$a\cdot\sigma(z)\ge\beta$ and multiplying both sides by the positive
denominator $1+\|z\|^2$, we find that $z$ belongs to the planar cut
exactly when
\begin{equation}\label{eq:cut}
  (\alpha-\beta)\|z\|^2+2b\cdot z-(\alpha+\beta)\ge0.
\end{equation}
The points of $\sigma(R)$ belong to $H$ exactly when their planar
preimages satisfy the reverse weak inequality. For $\alpha=\beta$,
\eqref{eq:cut} describes a closed halfplane if $b\ne0$. If $b=0$, then
$a=(b,\alpha)\ne0$ implies $\alpha\ne0$, and the left-hand side of
\eqref{eq:cut} is the constant $-2\alpha$. Since $R$ is nonempty and
$\sigma(R)\subseteq H$, the reverse inequality gives $-2\alpha<0$,
so the planar cut is empty. For any boundary plane through $N$,
substituting $\alpha=\beta$ into the equality in \eqref{eq:cut} gives
\begin{equation}\label{eq:north-pole-plane}
  2b\cdot z-2\alpha=0.
\end{equation}
If $b\ne0$, this equation describes a line. If $b=0$, then
$\alpha\ne0$, so it has no solution. Thus every plane through $N$
projects to a line or the empty set.

For $\alpha<\beta$, set $\Delta=\|b\|^2-(\beta-\alpha)(\alpha+\beta)$.
Completing the square in \eqref{eq:cut} gives
\begin{equation}
  \left\|z-\frac{b}{\beta-\alpha}\right\|^2
  \le \frac{\Delta}{(\beta-\alpha)^2}.
\end{equation}
The sign of $\Delta$ determines whether this cut is a disk of positive
radius, a singleton, or the empty set. Table~\ref{tab:planar-cuts}
summarizes all cases for $N\in H$.

\begin{table}[!htbp]
  \centering
  \captionsetup{labelfont=bf}
  \caption{Classification of planar cuts for proper closed halfspaces containing $N$.}
  \label{tab:planar-cuts}
  \small
  \renewcommand{\arraystretch}{1.25}
  \begin{tabular}{@{}ll@{}}
    \hline
    \textbf{Parameter conditions} & \textbf{Planar cut} \\
    \hline
    $\alpha<\beta$, $\Delta>0$ &
      Closed disk with center $b/(\beta-\alpha)$ and radius
      $\sqrt{\Delta}/(\beta-\alpha)$ \\
    $\alpha<\beta$, $\Delta=0$ & Singleton $\{b/(\beta-\alpha)\}$ \\
    $\alpha<\beta$, $\Delta<0$ & Empty set \\
    $\alpha=\beta$, $b\ne0$ & Closed halfplane $\{z:b\cdot z\ge\alpha\}$ \\
    $\alpha=\beta$, $b=0$, $\alpha>0$ & Empty set \\
    $\alpha=\beta$, $b=0$, $\alpha<0$ & Whole plane (excluded for a separator) \\
    \hline
  \end{tabular}
\end{table}

The reduction in the proof of
Lemma~\ref{lem:packing} adds an isolated vertex if necessary, so $G$ has
at least one vertex and the packing is nonempty.

The set $T$ contains $N$, $\sigma(L,0)$, $\sigma(0,L)$, and $\sigma(L,L)$.
Suppose these four points lie in a common plane. Since the plane contains
$N$, all planar points whose images lie in that plane satisfy
\eqref{eq:north-pole-plane} for the same $b$ and $\alpha$. In particular,
$(L,0)$, $(0,L)$, and $(L,L)$ all satisfy this equation, so its solution
set is nonempty and must be a line. But the first and third points lie
on the line $z_1=L$, while the second does not because $L>0$. Thus the
four points in $T$ are not coplanar, and $\operatorname{conv}(T)$ is
full-dimensional.

\begin{proof}[Proof of Theorem~\ref{thm:main}]
Let $P=\bigcap_{i=1}^{r} H_i$, where $H_i=\{x:a_i\cdot x\le\beta_i\}$
and $a_i\ne0$. If $a_i\cdot x<\beta_i$ for every $i$, then $x$ lies
in the interior of every $H_i$. Since the family is finite, a small
enough open ball around $x$ lies in all the halfspaces, so
$x\in\interior(P)$. If $a_i\cdot x\ge\beta_i$ for some $i$, then
every open ball around $x$ contains a point $x+\varepsilon a_i$
with $\varepsilon>0$ that lies outside $H_i$. Hence
$x\notin\interior(P)$. Thus a family of at most $k$ closed halfspaces
in $\R^3$, each containing $T$, is a feasible separator for the spherical
instance $(T,B,k)$ exactly when, for each blue point $q\in B$, there is
an index $i$ with $a_i\cdot q\ge\beta_i$.

We reduce Vertex Cover on planar graphs of maximum degree three to
\spsp{}. Given a Vertex Cover instance $(G,k_0)$, the construction in
Lemma~\ref{lem:packing} gives a disk packing whose contact graph is $G'$
and an equivalent Vertex Cover instance $(G',k)$, where
$k=k_0+\sum_{e\in E(G)}\ell_e$. We then use the packing to map $(G',k)$
to the spherical instance $(T,B,k)$ with the same budget $k$. The set
$T$ consists of $N$ and the images under $\sigma$ of the planar red
points, including the three added points; $B$ consists of the images
under $\sigma$ of the blue tangency points.

We first show that a vertex cover of $G'$ of size at most $k$ yields a
feasible separator for the spherical instance $(T,B,k)$. For each
selected vertex $v$, we construct one closed halfspace in $\R^3$ whose
planar cut is exactly the packing disk $D_v$. The goal is to keep $T$
in every halfspace while using the coverage of blue tangency points
by the selected disks to put each point of $B$ on the boundary of or
outside at least one halfspace.

If $G'$ has a vertex cover of size at most $k$, use the packing disk
$D_v$ of every selected vertex. Each such disk is represented by
\eqref{eq:cut} with $b=c_v$, $\alpha-\beta=-1$, and
$\alpha+\beta=\|c_v\|^2-r_v^2$. Thus
$\alpha=\frac12(\|c_v\|^2-r_v^2-1)$. If $c_v\ne0$, the normal vector
$(c_v,\alpha)$ is nonzero; if $c_v=0$, then
$\alpha=-(r_v^2+1)/2<0$. Hence every selected disk defines a proper
halfspace. Since $\beta-\alpha=1$ and $\Delta=r_v^2>0$, the first row
of Table~\ref{tab:planar-cuts} gives a disk with center $c_v$ and radius
$r_v$, namely $D_v$. The halfspace contains $N$ because $\alpha<\beta$
and contains the images of all planar red points because they lie
outside $D_v$. Every blue point satisfies
\eqref{eq:cut} for some selected disk because its edge has a selected
endpoint. This yields a feasible spherical separator.

Conversely, let at most $k$ halfspaces form a feasible separator.
Every blue point satisfies \eqref{eq:cut} for at least one halfspace.
Table~\ref{tab:planar-cuts} lists the possible cuts. An empty cut covers
no blue point and can be ignored. The interiors of the disk and halfplane
cuts avoid $R$. If a singleton cut covers the planar blue point $p_{uv}$,
its halfspace boundary meets the sphere only at $\sigma(p_{uv})$ and is
tangent there. Replace this
halfspace by the one representing $D_u$ (or $D_v$). This halfspace
contains $T$: it contains $N$, and every point of $R$ lies strictly
outside the chosen disk, so its image lies in the halfspace. Its
projected disk covers $p_{uv}$, so this
replacement preserves the singleton's blue coverage. By
Lemma~\ref{lem:cover}, each disk or halfplane cut covers only blue points
belonging to one packing disk. Choose the corresponding vertex for each
cut that covers at least one blue point. These at most $k$ vertices
cover all edges of $G'$.

The packing has one blue tangency point per edge of $G'$. Since the
construction adds at most two guards per unordered pair of blue points,
it produces $O(|E(G')|^2)$ guards.
By Lemmas~\ref{lem:packing} and~\ref{lem:guards}, their coordinates
and the packing coordinates have polynomial bit length. Projection
uses a fixed number of rational operations per point. This proves
NP-hardness in the binary Turing model.

For membership in NP, $\spsp{}$ is a restriction of $\psp$ with unit
blue-point weights and zero loss budget. The polynomial-size rational
certificates and polynomial-time verifier established for $\psp$
therefore apply directly~\cite[Theorems~11--13]{guo2026}. The additional
requirements that the input points lie on $\sphere$ and that
$\operatorname{conv}(T)$ be full-dimensional are checkable in polynomial
time by exact rational arithmetic.
\end{proof}


\begin{thebibliography}{99}

\bibitem{badanidiyuru2012}
A.~Badanidiyuru, R.~Kleinberg, and H.~Lee.
\newblock Approximating low-dimensional coverage problems.
\newblock In \emph{Proceedings of the 28th ACM Symposium on Computational
Geometry}, pages 161--170, 2012.
\newblock \href{https://doi.org/10.1145/2261250.2261274}{doi:10.1145/2261250.2261274}.

\bibitem{bereg2012}
S.~Bereg, S.~Cabello, J.~M. D{\'i}az-B{\'a}{\~n}ez, P.~P{\'e}rez-Lantero,
C.~Seara, and I.~Ventura.
\newblock The class cover problem with boxes.
\newblock \emph{Computational Geometry}, 45(7):294--304, 2012.
\newblock \href{https://doi.org/10.1016/j.comgeo.2012.01.014}{doi:10.1016/j.comgeo.2012.01.014}.

\bibitem{biedlkant1995}
T.~Biedl and G.~Kant.
\newblock A better heuristic for orthogonal graph drawings.
\newblock Technical Report UU-CS-1995-04, Department of Computer Science,
Utrecht University, 1995.
\newblock \href{https://ics-archive.science.uu.nl/research/techreps/repo/CS-1995/1995-04.pdf}{Full text}.

\bibitem{bonnet2018}
\'{E}. Bonnet, P. Giannopoulos, and M. Lampis.
\newblock On the parameterized complexity of red-blue points separation.
\newblock In \emph{12th International Symposium on Parameterized and Exact
Computation (IPEC 2017)}, volume 89 of \emph{Leibniz International
Proceedings in Informatics}, pages 8:1--8:13, 2018.
\newblock \href{https://doi.org/10.4230/LIPIcs.IPEC.2017.8}{doi:10.4230/LIPIcs.IPEC.2017.8}.

\bibitem{cannoncowen2004}
A.~H. Cannon and L.~J. Cowen.
\newblock Approximation algorithms for the class cover problem.
\newblock \emph{Annals of Mathematics and Artificial Intelligence},
40(3--4):215--223, 2004.
\newblock \href{https://doi.org/10.1023/B:AMAI.0000012867.03976.a5}{doi:10.1023/B:AMAI.0000012867.03976.a5}.

\bibitem{cerioli2011}
M.~R. Cerioli, L.~Faria, T.~O. Ferreira, and F.~Protti.
\newblock A note on maximum independent sets and minimum clique
partitions in unit disk graphs and penny graphs: complexity and
approximation.
\newblock \emph{RAIRO -- Theoretical Informatics and Applications},
45(3):331--346, 2011.
\newblock \href{https://doi.org/10.1051/ita/2011106}{doi:10.1051/ita/2011106}.

\bibitem{edelsbrunnerpreparata1988}
H.~Edelsbrunner and F.~P. Preparata.
\newblock Minimum polygonal separation.
\newblock \emph{Information and Computation}, 77(3):218--232, 1988.
\newblock \href{https://doi.org/10.1016/0890-5401(88)90049-1}{doi:10.1016/0890-5401(88)90049-1}.

\bibitem{garey1977}
M.~R. Garey and D.~S. Johnson.
\newblock The rectilinear Steiner tree problem is NP-complete.
\newblock \emph{SIAM Journal on Applied Mathematics}, 32(4):826--834, 1977.
\newblock \href{https://doi.org/10.1137/0132071}{doi:10.1137/0132071}.

\bibitem{guo2026}
Guannan Guo.
\newblock NP-completeness of the three-dimensional polyhedral separation
problem.
\newblock \href{https://arxiv.org/abs/2611.28644v1}{arXiv:2611.28644v1}, 2026.

\bibitem{megiddo1988}
N.~Megiddo.
\newblock On the complexity of polyhedral separability.
\newblock \emph{Discrete \& Computational Geometry}, 3(1):325--337, 1988.
\newblock \href{https://doi.org/10.1007/BF02187916}{doi:10.1007/BF02187916}.

\end{thebibliography}
\end{document}